# Radiative urban canyon cooling

*Yi Zhang [1]†, Fan Yang [1]†, Minghao Dong [1], Yuan Wang [1], Peijian Lin [1], Chenxi Wang [1], Han Wang [2], Shengbiao Wu [2], Chaoran Wang [1], Chenglong She [1], Senji Li [1], Shuang Xia [1], Haoze Chen [1], Philip C.Y. Chow [1], Ling Yang [1], Jiawei Zhou [1], Bin Chen [2], Xiaobo Yin [1,3,4]**

[1]Department of Mechanical Engineering, The University of Hong Kong, Hong Kong, China.

[2]Division of Landscape Architecture, Department of Architecture, Faculty of Architecture, The University of Hong Kong, Hong Kong, China.

[3]Department of Physics, The University of Hong Kong, Hong Kong, China.

[4]Kadoorie Center, The University of Hong Kong, Hong Kong, China.

† Y.Z. and F.Y. contributed equally to this work

* Corresponding E-mail: xbyin@hku.hk

**Deep urban canyons are among the most stubborn obstacles to alleviating urban heat. Even when all canyon surfaces are made of high-emissivity materials, non-uniform surface temperatures can still limit longwave heat escape through the canyon opening. Here we demonstrate that directional radiative control can enhance heat escape from non-isothermal urban canyons. Specular low-emissivity façades redirect ground-emitted infrared radiation towards the sky, while solar retro-reflectors return incident sunlight through the canyon opening. Compared to control canyons with high-solar-reflectance, high-infrared-emissivity materials, our model canyons achieved daytime ground cooling of up to 12 °C in outdoor experiments. Strikingly, the model canyon exhibits a lower ground temperature but a higher upward longwave irradiance through the canyon opening by over 120 W $m^{-2}$. When accounting for the retro-reflected solar radiation, the total outward radiative flux exceeds that of the control by over 150 W $m^{-2}$. The angle-dependent solar response provides passive seasonal selectivity. District-scale simulations of a Hong Kong neighbourhood predict approximately 2.0 °C of summer ground cooling, with a smaller potential winter cooling penalty. These findings show how directional control of shortwave and longwave radiation can reshape the energy balance of deep urban canyons.**

Urban temperatures are rising due to accelerated urbanization and changing climate, leading to widespread societal and environmental challenges[1,2]. More than 13,000 cities worldwide experience persistent overheating, affecting approximately 1.7 billion residents[3,4]. This excessive urban heat poses serious public health risks[5–10] and results in increased cooling demands and higher electricity consumption, which further exacerbate greenhouse gas emissions and strain urban infrastructure[11–13].

Deep urban canyons are among the most stubborn obstacles to alleviating urban heat. These narrow street corridors, flanked by tall buildings on both sides with limited sky exposure, restrict airflow and trap heat near the ground[14–17]. Existing mitigation strategies, such as enhancing ventilation and increasing green spaces through evapotranspiration[18,19], are constrained in deep urban canyons, where airflow is weak and space is limited[15,20]. In poorly ventilated canyons, widespread adoption of air-conditioning could further reinforce a positive feedback loop between outdoor warming, indoor cooling demand, and waste heat release[21,22].

Radiative heat exchange is central to the canyon energy balance: solar absorption drives daytime heating, whereas longwave radiation releases stored heat[14]. Reducing solar heat gain while enhancing outward infrared emission remains a viable strategy for cooling deep canyons. Both radiative functions have been extensively studied for cool roof applications, especially for buildings with large form factors[18,23,24]. However, neither conventional cool roof materials[18,23] nor recently emerging radiative super-cool materials[12,25–31] have yet shown clear effectiveness in deep canyons, where both solar and infrared radiation are repeatedly exchanged and often absorbed among the ground and canyon façades before escaping from the canyon[14]. For instance, for short wavelengths, rendering canyon façades white tends to redirect sunlight onto opposing walls and ground rather than allowing it to escape directly, which can also negatively affect urban aesthetics and human comfort[32,33]. At long infrared wavelengths, high-emissivity surfaces can effectively radiate heat only when they have an unobstructed view of the sky. Recent angularly asymmetric emitters can cool vertical surfaces by preferentially emitting infrared radiation toward the sky at oblique angles while suppressing radiative absorption from the ground[27,34]. However, angularly selective emission lowers the total hemispherical emissivity and reflects much ground-emitted thermal radiation back into the canyon, rather than allowing it to escape through the canyon opening.

Radiative heat transfer in deep, hot canyons requires careful analysis. The goal is not simply to increase the solar reflectance or infrared emissivity of every canyon surface, but to enhance the canyon’s overall outward radiation across both shortwave and longwave spectra. As illustrated in **Fig. 1a**, the temperature distribution within a deep canyon is inherently non-uniform, with hotter ground and cooler façades. This vertical temperature gradient arises from a combination of anthropogenic heat, solar gain, ineffective convective heat exchanges at the canyon top, restricted radiative heat exchanges through the limited sky view, as well as the heat stored in the ground and the urban fabric[35,36]. Much of the heat is trapped at the canyon bottom, while the overall outward radiation at the canyon’s top is constrained at a lower radiant temperature. In terms of the ground radiant temperature, the effective emissivity of the canyon is correspondingly reduced.

Here, we show that the heat escaping capability from a deep canyon can be enhanced using specular, low-emissivity façades that leverage the canyon’s non-isothermal characteristics. Counterintuitively, this approach cools the canyon by allowing more longwave radiation to escape through the canyon opening. Moreover, these façades incorporate uniquely designed solar retro-reflectors to minimize the solar heat gain by returning incident sunlight toward its source, simultaneously maximizing the outgoing solar and infrared radiation leaving the canyon. Careful consideration was given to the manufacturability of these solar and thermal photonic structures to ensure compatibility with mass production, enabling our experimental implementation over a relatively large scale. Outdoor tests in an emulated street canyon show that ground temperatures can be reduced by up to 12 °C during the day. The peak outward radiative flux can increase by over 150 W $m^{-2}$, and daytime radiative energy uptake decreases by over 40%. Additionally, district-scale simulations based on a real Hong Kong district predict a pronounced seasonal asymmetry: the 24-h mean ground-temperature reduction reaches approximately 2.0 °C under summer-solstice conditions but is limited to approximately 0.6 °C under winter-solstice conditions, providing strong summer heat mitigation while limiting the potential wintertime cooling penalty. The adoption of retro-reflective façades in different high-density cities with varying geoclimatic conditions can be simply tailored through the design of the façades’ optical properties. These results highlight the potential of managing solar and radiative heat flows on street canyon façades, paving the way for enhanced heat mitigation in urban canyons and the development of cooler and more sustainable cities.

The radiative contribution to the canyon energy balance is determined by the net shortwave and longwave fluxes crossing the canyon opening[14]:

$$Q^* = S^* + L^* = (S_{\downarrow} - S_{\uparrow}) + (L_{\downarrow} - L_{\uparrow}) \qquad \text{(Eq. 1)}$$

where $Q^*$ denotes the net radiation flux, and $S^*$ and $L^*$ represent the net shortwave (0.28–4 μm) and longwave (4–100 μm) radiation, respectively. A cutoff wavelength of 4 μm is used here because, at this wavelength, the spectral density of solar irradiance surpasses the emission of a room-temperature blackbody. The arrows ($\downarrow$, $\uparrow$) indicate incoming and outgoing fluxes across the canyon top. The shortwave and longwave contributions in Eq. 1 arise from distinct physical processes and are therefore examined and tackled separately. We first consider the longwave contribution. Field measurements have shown that road surfaces are generally substantially warmer than surrounding façades and can retain this heat after sunset[14,37,38]. Such nonuniform surface temperature characteristics of canyons and their effects on infrared heat radiation have often been overlooked. **Fig. 1a** shows an infrared image of a street canyon in Hong Kong, revealing the same pattern: the ground reaches an apparent temperature of approximately 51 °C, whereas the façades remain near 35 °C. This ground-façade temperature contrast fundamentally alters canyon-scale longwave heat exchange.

In a conventional canyon, schematically shown in **Fig. 1b**, where both ground and façades are typically highly emissive, thermal radiation emitted by the hot ground is absorbed by the cooler façades and re-emitted at lower temperatures, thereby limiting the net longwave radiation escaping the canyon’s opening. Assuming the canyon opening and the ground have the same surface area, the net radiative heat loss from the canyon top is less than the total heat emitted by the hot ground surfaces. In contrast, in a deep canyon with specularly reflective, low-emissivity façades, the façades reflect rather than absorb a larger fraction of the ground-emitted radiation, directing it toward the sky. Clearly, simply maximizing the emissivity of each canyon surface is insufficient; effectively enhancing the canyon’s overall radiative heat release necessitates considering the non-isothermal characteristics of the canyon environment.

To quantify this radiative heat loss from the canyon, we define the effective canyon emissivity, $\varepsilon_{\mathrm{eff}}$, as the ratio of the longwave heat release from a non-isothermal canyon to the total thermal emission at the canyon ground,

$$\varepsilon_{\mathrm{eff}} = \frac{L_{\mathrm{canyon}}(T_{\mathrm{g}}, T_{\mathrm{w}})}{L_{\mathrm{ground}}(T_{\mathrm{g}})} \qquad \text{(Eq. 2)}$$

To evaluate Eq. 2, we represent the non-isothermal canyon using a two-temperature model, where the ground has a surface temperature ($T_{\mathrm{g}}$) and the façade has a surface temperature ($T_{\mathrm{w}}$). Here, $L_{\mathrm{canyon}}(T_{\mathrm{g}}, T_{\mathrm{w}})$ denotes the net longwave radiation escaping the canyon, and $L_{\mathrm{ground}}(T_{\mathrm{g}})$ corresponds to the total thermal emission from the canyon ground. This effective canyon emissivity is not an intrinsic property of the façade material; rather, it measures the capacity for longwave radiation to escape within a specified canyon geometry and temperature distribution.

As shown in **Fig. 1c**, the overall effective canyon emissivity surprisingly decreases as the emissivity of the façades increases. The larger the temperature difference between the ground and the façades, the greater the reduction in effective emissivity. Here, we assume that the canyon opening and the ground have equal areas, and that the ground has unit emissivity. As a result, the corresponding outward longwave flux increases with the ground–façade temperature difference (Extended Data **Fig. 1**). It is worth noting that a high specular fraction of the infrared reflectance is essential for this enhancement, which becomes appreciable only when specular reflection accounts for approximately 80% or more of the total infrared reflectance (Extended Data **Fig. 2**). Obviously, canyon geometry also plays a key role. When the canyon aspect ratio, $H/W$, increases, specular low-emissivity façades show greater effectiveness than high-emissivity façades (Extended Data **Fig. 3**). Here $H$ and $W$ denote the canyon height and width, respectively.

Shortwave solar irradiance is a major contributor to urban heat. The canyon geometry influences solar access and shading, thereby determining how solar heating is distributed between the ground and façades[16]. However, regardless of the effect of shading, and without additional mitigation measures, a substantial portion – if not all – of the solar radiation entering a deep canyon is trapped through repeated reflections and scatterings between canyon surfaces, leading to increased absorption and elevated temperatures. Solar reflective façades, especially diffusely reflective ones such as white paint, have been extensively studied for reducing solar heating. However, as illustrated in **Fig. 1d**, they scatter wall-intercepted sunlight over a broad range of directions, allowing some of it to reach the ground or opposing façades rather than escape through the canyon opening. Highly reflective façade treatments may also increase pedestrians’ radiant exposure and cause glare or visual discomfort[32,33,39].

Redirecting shortwave solar radiation back toward its source therefore becomes an appealing solution. Retro-reflective façades have recently been proposed as an alternative to mitigate solar heat gain[40–43] by directing wall-intercepted sunlight, as schematically illustrated in **Fig. 1d**, toward the incident solar direction and through the canyon opening. This reduces solar absorption by preventing reflected and scattered sunlight from re-entering the canyon, potentially offering maximum solar heat relief within the canyon. Using a canyon with $H/W = 2$ and a solar-absorbing ground as an example, **Fig. 1e** shows that ideal retro-reflective façades reduce daily ground solar absorption by approximately 55% to nearly 100% relative to ideal diffusely reflective façades, depending on latitude and day of year. Because retroreflection returns wall-intercepted sunlight toward the incident direction, the relative reduction in ground solar absorption is only weakly sensitive to $H/W$ once the canyon is sufficiently deep. While the reduction in solar heat gain is significant, designing a retro-reflector capable of accepting large incidence angles and manufacturing such retro-reflecting façades at large scale remains a challenge.

**Fig. 2a** illustrates schematically the façade designed for heat mitigation in deep canyon environments. The façade consists of optically clear materials. It combines a specular low-emissivity front surface and solar retro-reflective structures on the back. The retroreflectance is achieved using a periodic array of tilted corner cubes, each comprising three mutually orthogonal facets that, within a specific angular range, return incident sunlight toward its source via three successive total internal reflections.

A prototype of this façade is shown in **Fig. 2b**, measuring 1.2 m × 2.4 m, assembled by tilting retro-reflective low-emissivity tiles, each 10 cm × 10 cm in size (**Fig. 2c**). Each tile comprised a periodic corner-cube array with a pitch, defined as the center-to-center spacing between adjacent corner-cube units, of 2 mm. The tiles were fabricated from optically clear polymethyl methacrylate (PMMA) or polycarbonate (PC) using injection molding. The tile size is only limited by the cost and manufacturing time of the mold, but can be straightforwardly scaled up to 1 to 2 meters for building-envelope applications. Both PMMA and PC are widely used transparent thermoplastics in architectural glazing and building envelopes due to their low weight, high optical transparency, and scalable formability[44,45]. The PMMA results are presented here because of its slightly higher optical clarity. It also has improved molding fidelity and lower susceptibility to molding-induced birefringence compared to PC, which helps maintain the optical uniformity of the corner-cube array[44,46]. To ensure a mirror-like surface quality and minimize edge chamfering, the mold was produced through a process known as “pin-bundling-electroforming”[47,48]. This process yields smooth, reflective surfaces with sharp edges, essential for optimal optical performance. Although demonstrated with PMMA, the optical design can be adapted to other materials, such as PC or even glass for building-scale deployment.

As shown in **Fig. 2c**, the retro-reflective tiles exhibit strong optical anisotropy, as evidenced by their different appearances under different viewing directions. Under oblique incidence (direction 1), emulating sunlight intercepted by a vertically mounted façade, tile (1) shows strong retroreflection. In contrast, from direction (2), emulating a façade in front of the viewer, and direction (3), oriented opposite to direction (1), the tile reflects only limited light toward the viewer, thereby reducing the potential risk of glare at pedestrian level when used as canyon façades. Retroreflectance, defined as the fraction of incident power returned toward its source, depends on both the corner-cube tilt angle, $\beta$, and the incidence angle, $\theta_i$. Here, $\beta$ is measured relative to the flat front surface, whereas $\theta_i$ is measured between the incident ray and the surface normal (**Fig. 2a** and Extended Data **Fig. 4**). The corner-cube tilt angle, $\beta$, influences the angular range over which high retroreflectance is obtained (Extended Data **Fig. 4**). Since the distribution of incident angle $\theta_i$ on a vertical façade varies with solar elevation and façade orientation, $\beta$ also affects the seasonal shortwave response. Decreasing $\beta$ shifts the high retroreflectance range toward larger $\theta_i$ values, which are more common on sunlit vertical façades during high summer solar elevations, while reducing retroreflection at smaller $\theta_i$ values typical of winter conditions. The prototype with $\beta = 20°$ was chosen to provide broad coverage of the moderate-to-high incidence angles examined experimentally. For this structure, as shown in **Fig. 2d**, the measured retroreflectance peaked at $\theta_i \approx 55°$ and remained significant across the angle range relevant to both experiments (**Fig. 2d**). At small and highly oblique incidence angles, retroreflectance decreases because the conditions for total internal reflection are not fully satisfied, resulting in optical leakage. Metallizing the back surfaces of the corner cubes could help recover this leakage. In experiments, we instead placed a diffuse solar-reflective polyethylene terephthalate (PET) film (LGT150RA, Huizhou Langu Electronic Technology Co., Huizhou, China; solar reflectance, ~ 0.94) behind the tile to recycle light transmitted at off-design incidence angles, thereby maintaining high total reflectance across the measured angular range (**Fig. 2d**). Similarly, instead of directly coating the front surface of the façade with a high-quality, visibly transparent low-emissivity coating such as indium tin oxide (ITO) [49], we laminated the front surface with a commercial ITO-coated PET film (SMH19H-5, Shenzhen Siyu Industrial Products, Shenzhen, China). Angle-resolved measurements showed that the façade’s 300 K blackbody-weighted specular reflectance over the 4–20 μm wavelength range remained between 0.91 and 0.95 for incidence angles from 30° to 65°, decreasing to 0.77 at 80° (Extended Data **Fig. 5**). Its high spectral reflectance is also illustrated in **Fig. 2e**. The inset thermal image qualitatively confirms the mirror-like character of the ITO surface. It is worth noting that the optical performance, both the shortwave solar and the longwave infrared, of the façade is largely independent of the pitch of the corner cubes. A fine pitch can improve the visual uniformity of the tile, but substantially increase the manufacturing demands on both mold fabrication and injection molding. We therefore chose a pitch of 2 mm to balance molding fidelity and visual appearance.

To evaluate the façade prototype, shown in **Fig. 2f**, we constructed two geometrically identical model canyons, each 40 cm tall with 20 cm × 20 cm openings ($H/W = 2$). Both contained identical high-emissivity asphalt grounds and used the same structural materials to maintain comparable total thermal mass. The walls and ground were insulated with 10-cm-thick expanded polystyrene foam to minimize conductive heat exchange. The experimental canyon used retro-reflective low-emissivity walls, whereas the control used highly reflective high-emissivity walls with a solar reflectance of 0.94 and an infrared emissivity greater than 0.9. We examined their longwave and shortwave responses separately. In the first experiment, the ground was maintained at various temperatures using an electric heater embedded underneath the ground, while the façade temperatures were allowed to evolve freely. Neither canyon was illuminated by sunlight. At the same ground temperature, thermal images indicate a stronger outward longwave signal from the experimental canyon than from the control (**Fig. 2g**). Quantitative pyrgeometer measurements confirm that the difference in outward longwave flux increases with ground temperature (**Fig. 2h**). At a ground temperature of approximately 60 °C, the experimental canyon exhibited approximately 90 W $m^{-2}$ higher upward longwave radiation than the control canyon. Calculations based on the measured surface temperatures agree well with the experimental results.

To evaluate shortwave performance, we placed both model canyons beneath a solar simulator at an irradiance of 700 W $m^{-2}$ and recorded their steady-state ground temperatures at incidence angles, $\theta_i$, ranging from 55° to 75° (**Fig. 2i**). Because retro-reflective surfaces reflect incident sunlight back toward its source rather than scattering it diffusely, the amount of solar heat trapped in the experimental canyon is substantially reduced compared with the control canyon. As a result, the steady ground temperature in the experimental canyon remains consistently lower, as shown in **Fig. 2j**. The ground-temperature difference was largest near $\theta_i$ = 55°–60°, reaching approximately 10 °C.

We then moved the experiment outdoors (**Fig. 3a**). The study was conducted on summer days in Hong Kong, providing a representative hot and humid climate for evaluation. A representative thermal image of the two model canyons at noon is shown in **Fig. 3b**. The ground in the control canyon is substantially hotter than that in the experimental canyon with solar retro-reflective low-emissivity façade prototypes. Meanwhile, in the infrared image, the experimental canyon appears overall brighter because the low-emissivity façades act as infrared mirrors, directing thermal emission from the ground to the canyon opening.

Two sets of pyranometers and pyrgeometers were positioned above the model canyons to continuously measure the upward and downward hemispherically integrated shortwave and longwave irradiance at each canyon opening. Fig. 3c and 3d show continuous 48-hour measurements of the upward and downward shortwave and longwave irradiances, respectively, whereas **Fig. 3e** shows the net all-wave radiative flux, $Q^*$. For shortwave radiation (**Fig. 3c**), the experimental canyon exhibited consistently higher outgoing solar flux than the control. Around noon, the experimental canyon increased the outward shortwave and longwave fluxes by approximately 50 and 120 W $m^{-2}$, respectively. The resulting increase in total outward radiative flux exceeded 150 W $m^{-2}$ and reduced the instantaneous net radiative heat gain by 60–80%. Integrated over the daytime intervals shown in **Fig. 3e**, the net radiative energy uptake was 43% lower than that in the control. If conventional façades with low solar reflectance (0.1–0.35) were considered instead of the highly reflective high-emissivity surfaces used here in the control canyon, the relative benefit of the retro-reflective low-emissivity façade prototype would be even greater. The stronger radiative heat-relief capability of the retro-reflective low-emissivity façades will clearly lead to a much lower temperature within the experimental canyon. Solar retroreflection dominates under direct sunlight, whereas longwave redirection remains active after sunset. Together, these complementary mechanisms can reduce ground temperature and pedestrian-level radiant heat exposure, with potential benefits for outdoor thermal comfort. **Fig. 3f** shows the ground and ambient air temperatures measured throughout the two-day experiment. The experimental canyon shows a lower ground temperature, with a maximum reduction of 12 °C compared to the control. In the experiment, the nighttime temperature difference was small because little heat was stored during the day in these model canyons with small thermal mass. Real pavements and buildings have much greater thermal mass and release substantial stored heat at night. The ground temperature reduction is expected to be larger at night in an actual deep canyon.

Incorporating retro-reflective and low-emissivity façades broadly could provide significant heat relief in high-density cities. **Fig. 4** shows urban microclimate simulations for a 300 m × 700 m high-density district in Sai Ying Pun, Hong Kong. These district-scale energy-balance and microclimate simulations were based on the site-specific three-dimensional urban geometry shown in **Fig. 4a**, which preserved the building footprints, heights, and street layout while omitting fine architectural details. Convective heat transfer was modeled using a prescribed height-dependent wind-speed profile, with the local convective heat-transfer coefficients calculated from the corresponding wind speeds [14]. The buildings were modeled as concrete and the ground as wet soil, using thermophysical properties detailed in Methods. The roofs and ground were assigned solar albedos of 0.4 and 0.2, respectively, and infrared emissivities of 0.93 and 0.90. The control case used conventional walls with a solar albedo of 0.4 and an infrared emissivity of 0.93. In the district-scale simulations, the retro-reflective, low-emissivity façade with a smaller corner-cube tilt angle of 10° (Extended Data **Fig. 4**) was employed instead of $20^{\circ}$, further shifting the high retroreflectance range toward larger incident angles. This configuration provides passive seasonal selectivity, favoring the rejection of high-elevation summer sunlight while allowing more solar gain during lower-elevation winter conditions. The façade’s specular infrared reflectance is assumed to be 0.9. Other building and environment parameters are consistent with conventional microclimate models such as ENVI-met [50]. Solar trajectories of both the summer and winter solstices were used to represent the longest and the shortest daylight duration in Hong Kong, with clear-sky solar exposure assumed.

**Fig. 4b** shows the converged diurnal ground-temperature profiles under summer- and winter-solstice conditions. Under summer-solstice conditions, the retro-reflective, low-emissivity façades reduce the district-mean ground temperature by 2.13 °C during the day and 1.87 °C at night, demonstrating a substantial cooling effect over the district. The persistence of cooling after sunset is consistent with reduced daytime heat storage and continued longwave heat release at night. Notably, the district-scale cooling response exhibits a pronounced seasonal asymmetry. Under winter-solstice conditions, the temperature reduction is significantly smaller, approximately 0.6 °C.

In **Fig. 4c**, we further summarize the ground-temperature reductions averaged over the full 24-hour cycle, daytime, and nighttime at both summer and winter solstices. During the winter season, the low solar altitudes mean the façades do not meet the retro-reflective conditions and instead diffusively reflect incident sunlight much like white paint. Consequently, the observed winter temperature reduction is primarily due to this diffuse reflection. This pronounced seasonal asymmetry is favorable for heat mitigation: the façades provide substantially stronger cooling under summer heat stress, while the residual cooling in winter—and the potential wintertime penalty—remains modest. Additionally, in both seasons, if the building interior is air-conditioned, the low-emissivity façades further help to retain heat within the building, thereby reducing outward radiative heat loss in winter and inward radiative heat gain in summer.

This seasonal contrast in the ground-temperature response is also reflected in the 24-hour radiative energy balances (**Fig. 4d**). Under summer-solstice conditions, the retro-reflective, low-emissivity façades reduce the total radiative heat load by 1.95 MJ $m^{-2}$ $day^{-1}$, with shortwave and longwave reductions of 1.73 and 0.21 MJ $m^{-2}$ $day^{-1}$, respectively. In contrast, under winter-solstice conditions, the total reduction decreases to only 0.34 MJ $m^{-2}$ $day^{-1}$—approximately one-sixth of the summer value—with corresponding shortwave and longwave reductions of 0.23 and 0.11 MJ $m^{-2}$ $day^{-1}$. Thus, the façades substantially reduce radiative heat gain in summer while only minimally perturbing the winter radiative balance. If necessary, cities at different latitudes could optimize façade designs—such as adjusting the corner-cube tilt angles—to better suit seasonal needs. Overall, these results demonstrate a favorable seasonal asymmetry aligned with realistic urban morphology.

In summary, enhancing the surface emissivity of the urban built environment is insufficient for releasing heat in deep urban canyons due to the reduced effective emissivity at the canyon opening.

By integrating specular mid-infrared reflection and solar retroreflection into scalable low-emissivity tiles, the vertical façade simultaneously reduces solar trapping and promotes longwave heat escape. Experiments and simulations demonstrate increased outward radiation, lowered ground temperatures, and reduced heat uptake—showing that canyon temperatures can decrease as outward longwave flux increases. This highlights directional radiative control as a key design principle for non-isothermal urban systems, with potential applications in various built environments.

# References

1. Mondal, N. *et al.* Patterns, drivers, and trends of urban cooling demand across global cities. *Nature Communications* **17**, 5455 (2026).

2. Santamouris, M. & Vasilakopoulou, K. Passive cooling for the built environment. *Nature Reviews Clean Technology* **2**, 571–587 (2026).

3. Feng, J. *et al.* Overheating of Cities: Magnitude, Characteristics, Impact, Mitigation and Adaptation, and Future Challenges. *Annual Review of Environment and Resources* **48**, 651–679 (2023).

4. Tuholske, C. *et al.* Global urban population exposure to extreme heat. *Proceedings of the National Academy of Sciences* **118**, e2024792118 (2021).

5. Chan, E. Y. Y., Goggins, W. B., Yue, J. S. K. & Lee, P. Hospital admissions as a function of temperature, other weather phenomena and pollution levels in an urban setting in China. *Bull World Health Organ* **91**, 576–584 (2013).

6. Nieuwenhuijsen, M. J. Climate crisis, cities, and health. *The Lancet* **404**, 1693–1700 (2024).

7. Manoli, G. *et al.* Magnitude of urban heat islands largely explained by climate and population. *Nature* **573**, 55–60 (2019).

8. Chen, S. *et al.* Long-term impacts of heatwaves on accelerated ageing. *Nat. Clim. Chang.* **15**, 1000–1007 (2025).

9. Wang, S. *et al.* Dual impact of global urban overheating on mortality. *Nat. Clim. Chang.* **15**, 497–504 (2025).

10. Vicedo-Cabrera, A. M. *et al.* The burden of heat-related mortality attributable to recent human-induced climate change. *Nat. Clim. Chang.* **11**, 492–500 (2021).

11. Zhao, L. *et al.* Global multi-model projections of local urban climates. *Nat. Clim. Chang.* **11**, 152–157 (2021).

12. Haddad, S. *et al.* Quantifying the energy impact of heat mitigation technologies at the urban scale. *Nat Cities* **1**, 62–72 (2024).

13. Fang, T. *et al.* Observed evaporative cooling of urban trees and lawns during heatwaves. *Nat Cities* **2**, 1183–1193 (2025).

14. Oke, T. R., Mills, G., Christen, A. & Voogt, J. A. *Urban Climates*. (Cambridge University Press, Cambridge, 2017). doi:10.1017/9781139016476.

15. Peng, L. *et al.* Wind weakening in a dense high-rise city due to over nearly five decades of urbanization. *Building and Environment* **138**, 207–220 (2018).

16. Muniz-Gäal, L. P., Pezzuto, C. C., de Carvalho, M. F. H. & Mota, L. T. M. Urban geometry and the microclimate of street canyons in tropical climate. *Building and Environment* **169**, 106547 (2020).

17. Vautard, R., Cattiaux, J., Yiou, P., Thépaut, J.-N. & Ciais, P. Northern Hemisphere atmospheric stilling partly attributed to an increase in surface roughness. *Nature Geosci* **3**, 756–761 (2010).

18. Santamouris, M. Cooling the cities–a review of reflective and green roof mitigation technologies to fight heat island and improve comfort in urban environments. *Solar energy* **103**, 682–703 (2014).

19. Qiu, G. *et al.* Effects of Evapotranspiration on Mitigation of Urban Temperature by Vegetation and Urban Agriculture. *Journal of Integrative Agriculture* **12**, 1307–1315 (2013).

20. Xue, Y., Zhao, Y., Mei, S.-J., Chao, Y. & Carmeliet, J. Impact of street canyon morphology on heat and fluid flow: an experimental water tunnel study using simultaneous PIV-LIF technique. *Experimental Thermal and Fluid Science* **150**, 111066 (2024).
21. Ohashi, Y. *et al.* Influence of air-conditioning waste heat on air temperature in Tokyo during summer: Numerical experiments using an urban canopy model coupled with a building energy model. *Journal of Applied Meteorology and climatology* **46**, 66–81 (2007).
22. Salamanca, F., Georgescu, M., Mahalov, A., Moustaoui, M. & Wang, M. Anthropogenic heating of the urban environment due to air conditioning. *Journal of Geophysical Research: Atmospheres* **119**, 5949–5965 (2014).
23. Akbari, H. & Matthews, H. D. Global cooling updates: Reflective roofs and pavements. *Energy and Buildings* **55**, 2–6 (2012).
24. Levinson, R. & Akbari, H. Potential benefits of cool roofs on commercial buildings: conserving energy, saving money, and reducing emission of greenhouse gases and air pollutants. *Energy Efficiency* **3**, 53–109 (2010).
25. Yin, X., Yang, R., Tan, G. & Fan, S. Terrestrial radiative cooling: Using the cold universe as a renewable and sustainable energy source. *Science* **370**, 786–791 (2020).
26. Zhai, Y. *et al.* Scalable-manufactured randomized glass-polymer hybrid metamaterial for daytime radiative cooling. *Science* **355**, 1062–1066 (2017).
27. Xie, F. *et al.* Subambient daytime radiative cooling of vertical surfaces. *Science* **386**, 788–794 (2024).
28. Lin, K. *et al.* Hierarchically structured passive radiative cooling ceramic with high solar reflectivity. *Science* **382**, 691–697 (2023).
29. Li, T. *et al.* A radiative cooling structural material. *Science* **364**, 760–763 (2019).

30. Raman, A. P., Anoma, M. A., Zhu, L., Rephaeli, E. & Fan, S. Passive radiative cooling below ambient air temperature under direct sunlight. *Nature* **515**, 540–544 (2014).
31. Zhang, Y. *et al.* Daytime radiative freezing. *Science Bulletin* **70**, 29–32 (2025).
32. Fu, Y. *et al.* Photoluminescent radiative cooling for aesthetic and urban comfort. *Nat Sustain* **8**, 1328–1339 (2025).
33. Salvati, A. *et al.* Impact of reflective materials on urban canyon albedo, outdoor and indoor microclimates. *Building and Environment* **207**, 108459 (2022).
34. Zhou, J. *et al.* Angle-selective thermal emitter for directional radiative cooling and heating. *Joule* **7**, 2830–2844 (2023).
35. Giovannini, L., Zardi, D. & De Franceschi, M. Characterization of the thermal structure inside an urban canyon: field measurements and validation of a simple model. *Journal of Applied Meteorology and Climatology* **52**, 64–81 (2013).
36. Harman, I. N. & Belcher, S. E. The surface energy balance and boundary layer over urban street canyons. *Quarterly Journal of the Royal Meteorological Society: A journal of the atmospheric sciences, applied meteorology and physical oceanography* **132**, 2749–2768 (2006).
37. Nakamura, Y. & Oke, T. R. Wind, temperature and stability conditions in an east-west oriented urban canyon. *Atmospheric Environment (1967)* **22**, 2691–2700 (1988).
38. Niachou, K., Livada, I. & Santamouris, M. Experimental study of temperature and airflow distribution inside an urban street canyon during hot summer weather conditions—Part I: Air and surface temperatures. *Building and Environment* **43**, 1383–1392 (2008).
39. Speroni, A. *et al.* Experimental assessment of the reflection of solar radiation from façades of tall buildings to the pedestrian level. *Sustainability* **14**, 5781 (2022).

40. Huang, X., Bou-Zeid, E., Pigliautile, I., Pisello, A. L. & Mandal, J. Optimizing retro-reflective surfaces to untrap radiation and cool cities. *Nat Cities* **1**, 275–285 (2024).

41. Han, Y., Taylor, J. E. & Pisello, A. L. Toward mitigating urban heat island effects: Investigating the thermal-energy impact of bio-inspired retro-reflective building envelopes in dense urban settings. *Energy and Buildings* **102**, 380–389 (2015).

42. Qin, Y., Liang, J., Tan, K. & Li, F. A side by side comparison of the cooling effect of building blocks with retro-reflective and diffuse-reflective walls. *Solar Energy* **133**, 172–179 (2016).

43. Yuan, J., Shimazaki, Y., Zhang, R., Masuko, S. & Cao, S.-J. Can retro-reflective materials replace diffuse highly reflective materials for urban buildings’ wall to improve outdoor thermal comfort? *Heliyon* **9**, e14872 (2023).

44. Kosmalska-Olańska, A., Olszewski, J. & Masek, A. A brief review of optical polymers in material engineering. *Express Polymer Letters* **18**, 1291–1326 (2024).

45. Weimar, T. & López, S. A. Research on thin glass-polycarbonate composite panels. in *Challenging Glass Conference Proceedings* vol. 6 271–280 (2018).

46. Wimberger-Friedl, R. The peculiar rheo-optical behavior of bisphenol A-polycarbonate and polymethylmethacrylate. *Rheologica acta* **30**, 329–340 (1991).

47. Milliken, N., Tutunea-Fatan, O. R. & Bordatchev, E. V. Analysis of surface quality during fabrication of automotive retroreflectors. *Measurement* **134**, 649–657 (2019).

48. Milan, N., Sorgato, M., Parenti, P., Annoni, M. & Lucchetta, G. Effects of micromilled NiP mold surface topography on the optical characteristics of injection molded prismatic retroreflectors. *Precision Engineering* **61**, 126–135 (2020).

49. Reidinger, M., Rydzek, M., Scherdel, C., Arduini-Schuster, M. & Manara, J. Low-emitting transparent coatings based on tin doped indiumoxide applied via a sol–gel routine. *Thin Solid Films* **517**, 3096–3099 (2009).

50. Bruse, M. & Fleer, H. Simulating surface–plant–air interactions inside urban environments with a three dimensional numerical model. *Environmental modelling & software* **13**, 373–384 (1998).

51. Zhang, X., Qiu, J., Zhao, J., Li, X. & Liu, L. Complex refractive indices measurements of polymers in infrared bands. *Journal of Quantitative Spectroscopy and Radiative Transfer* **252**, 107063 (2020).

52. Zhang, X., Qiu, J., Li, X., Zhao, J. & Liu, L. Complex refractive indices measurements of polymers in visible and near-infrared bands. *Applied optics* **59**, 2337–2344 (2020).

53. Neville, A. M. *Properties of Concrete*. (Pearson Education India, 1963).

54. Farouki, O. Thermal properties of soils. (1981).

55. de Munck, C., Lemonsu, A., Masson, V., Le Bras, J. & Bonhomme, M. Evaluating the impacts of greening scenarios on thermal comfort and energy and water consumptions for adapting Paris city to climate change. *Urban Climate* **23**, 260–286 (2018).

56. Zhao, D. *et al.* Radiative sky cooling: Fundamental principles, materials, and applications. *Applied Physics Reviews* **6**, 021306 (2019).

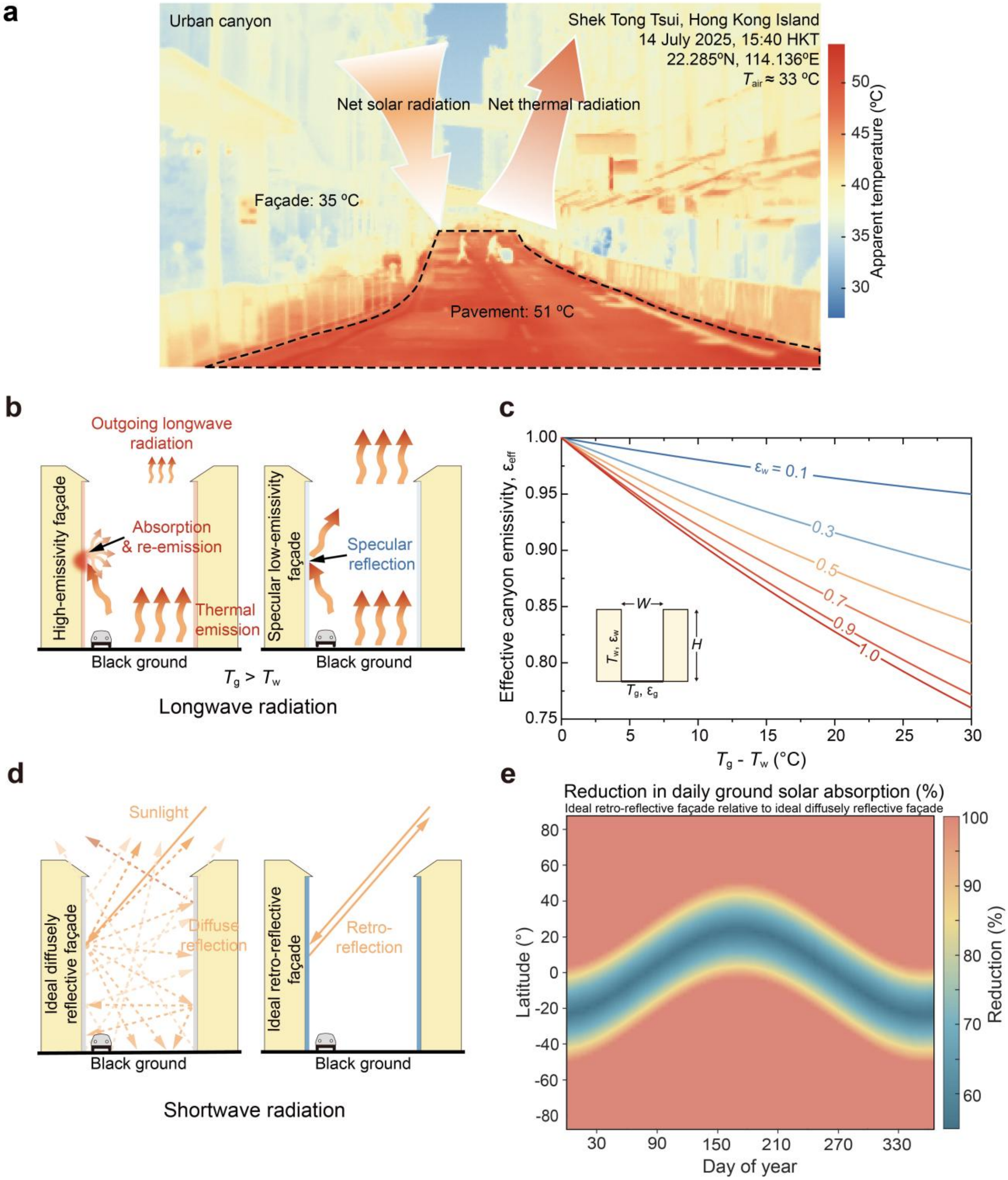

**Fig. 1. Redirecting longwave and shortwave radiation mitigates heat trapping in urban canyons.** (**a**) Panoramic infrared image of an urban canyon in Shek Tong Tsui, Hong Kong Island. The color scale indicates apparent surface temperature assuming emissivity of 0.95. The annotations indicate apparent surface temperatures of approximately 51 and 35 °C at representative pavement and façade locations, respectively. (**b**) Longwave radiative exchange in urban canyons with high-emissivity façades and specular low-emissivity façades. High-emissivity façades absorb thermal radiation emitted by the hot ground and re-emit it at lower temperatures, limiting net longwave heat release through the canyon opening. In contrast, specular low-emissivity façades reflect more thermal radiation toward the sky. (**c**) Simulated effective canyon emissivity, ($\varepsilon_{\mathrm{eff}}$), as a function of the ground–façade temperature difference, $T_{\mathrm{g}} - T_{\mathrm{w}}$, for different façade emissivities, $\varepsilon_{\mathrm{w}}$. The simulations assume a canyon aspect ratio of $H/W = 2$, $T_{\mathrm{w}} = 30\,°C$, and a ground emissivity of $\varepsilon_{\mathrm{g}} = 1$. Lower façade emissivity results in higher effective canyon emissivity, with the enhancement becoming more pronounced as the ground–façade temperature difference increases. (**d**) Schematic comparison of shortwave radiative exchange in canyons with ideal diffusely reflective façades and ideal retro-reflective façades. Diffuse reflection redirects part of the wall-intercepted sunlight in all angles, whereas retroreflection returns it toward the incident solar direction and promotes its escape through the canyon opening. (**e**) Percentage reduction in daily solar energy absorbed by the ground for ideal retro-reflective façades relative to ideal diffusely reflective façades, calculated as $100 \times (A_{\mathrm{diffuse}} - A_{\mathrm{retro}})/A_{\mathrm{diffuse}}$, where $A_{\mathrm{diffuse}}$ and $A_{\mathrm{retro}}$ are the daily ground-absorbed solar energies in the diffusely reflective and retro-reflective cases, respectively. The simulations assume a canyon aspect ratio of $H/W = 2$, unit ground solar absorptance, and unit façade solar reflectance, with ideally diffuse and ideal retro-reflective angular distributions in the respective cases.

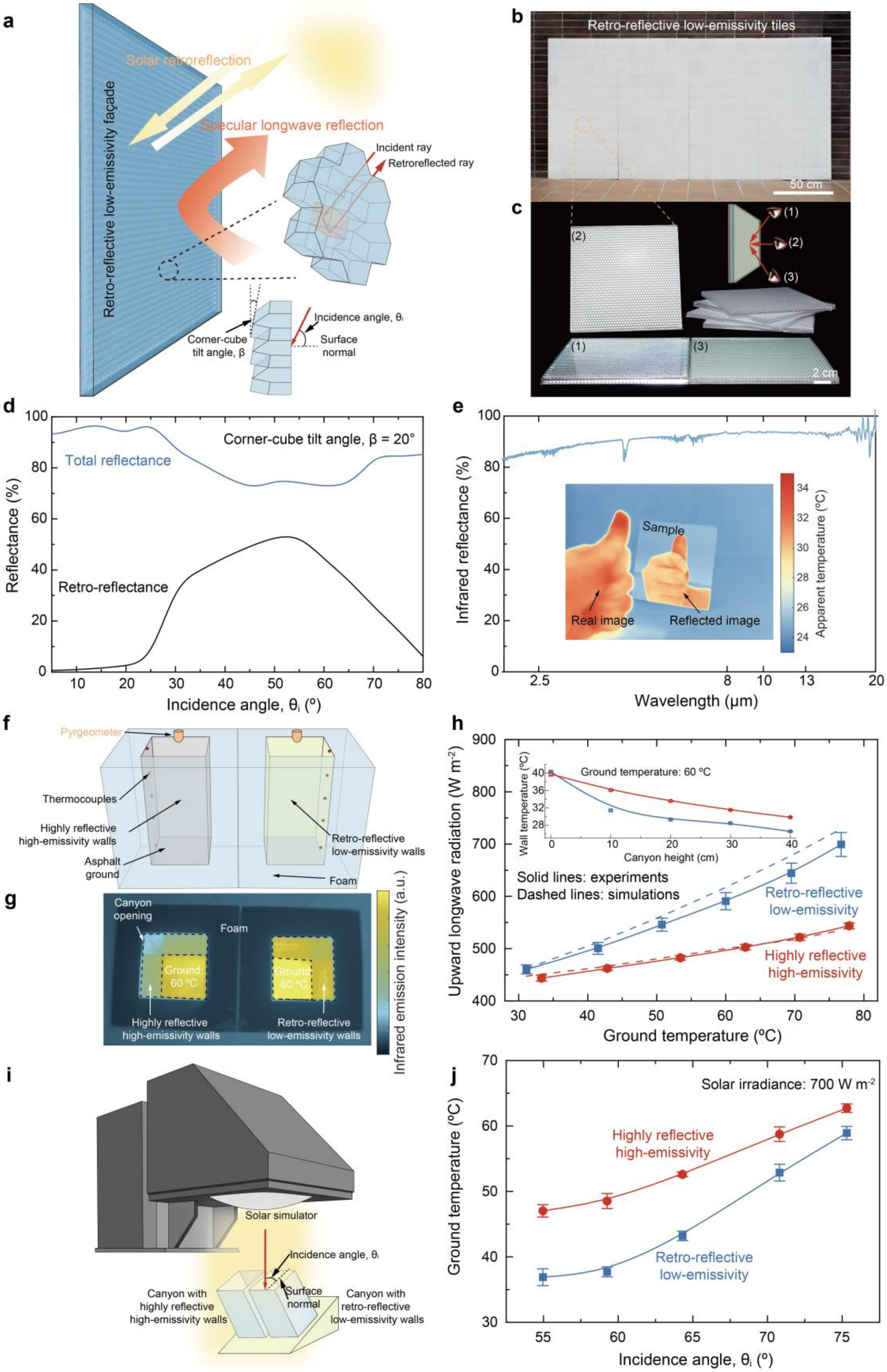

a
Solar retroreflection
Specular longwave reflection
Retro-reflective low-emissivity façade
Incident ray
Retroreflected ray
Incidence angle, $θ_i$
Corner-cube tilt angle, β
Surface normal
b
Retro-reflective low-emissivity tiles
50 cm
c
(1)
(2)
(3)
(2)
(1)
(3)
2 cm
d
Corner-cube tilt angle, β = 20°
Total reflectance
Retro-reflectance
Reflectance (%)
0 20 40 60 80 100
10 20 30 40 50 60 70 80
Incidence angle, $θ_i$ (°)
e
Infrared reflectance (%)
0 20 40 60 80 100
2.5 8 10 13 20
Wavelength (μm)
Sample
Real image
Reflected image
Apparent temperature (°C)
24 26 28 30 32 34
f
Pyrgeometer
Thermocouples
Highly reflective high-emissivity walls
Asphalt ground
Retro-reflective low-emissivity walls
Foam
g
Canyon opening
Foam
Ground: 60 °C
Ground: 60 °C
Highly reflective high-emissivity walls
Retro-reflective low-emissivity walls
Infrared emission intensity (a.u.)
h
Upward longwave radiation (W $m^{-2}$)
400 500 600 700 800 900
30 40 50 60 70 80
Ground temperature (°C)
Wall temperature (°C)
28 32 36 40
0 10 20 30 40
Canyon height (cm)
Ground temperature: 60 °C
Solid lines: experiments
Dashed lines: simulations
Retro-reflective low-emissivity
Highly reflective high-emissivity
i
Solar simulator
Incidence angle, $θ_i$
Surface normal
Canyon with highly reflective high-emissivity walls
Canyon with retro-reflective low-emissivity walls
j
Solar irradiance: 700 W $m^{-2}$
Highly reflective high-emissivity
Retro-reflective low-emissivity
Ground temperature (°C)
30 40 50 60 70
55 60 65 70 75
Incidence angle, $θ_i$ (°)

**Fig. 2. Scalable retro-reflective low-emissivity tiles.** (**a**) Conceptual design of a façade combining solar retroreflection with specular longwave reflection. The magnified schematic shows three successive total internal reflections within a tilted corner cube. The corner-cube tilt angle, β, is measured relative to the flat front surface of the tile, whereas the incidence angle, $\theta_i$, is measured between the incident ray and the surface normal. (**b**) Photograph of a 1.2 m × 2.4 m façade assembled from 10 cm × 10 cm retro-reflective low-emissivity tiles, each comprising a corner-cube array with a pitch of 2 mm. (**c**) Directional appearance of the tiles under coaxial camera–flash illumination. Tile (1), representing an obliquely oriented vertical façade, shows strong retroreflection toward the coaxial camera and flash. Tile (2), representing a façade facing the viewer, and tile (3), oriented opposite to tile (1), return comparatively little light toward the viewer. This directional response reduces off-design reflection toward pedestrian-level viewing directions and therefore the potential for glare. (**d**) Measured retroreflectance and total reflectance at 633 nm as functions of the incidence angle, $\theta_i$, for a tile with $\beta = 20°$. Retroreflectance, determined from the power returned toward the source, reaches a maximum of approximately 52% at $\theta_i = 55°$. Total reflectance was measured using an integrating sphere with a diffuse solar-reflective PET film placed behind the corner-cube array and remains above approximately 70% over the measured angular range. (**e**) Spectral infrared reflectance of the complete tile measured using an integrating sphere. The reflectance exceeds 90% across most of the 4–20 μm thermal-infrared range. The inset thermal image shows a hand and its reflected image, demonstrating the specular infrared reflection of the low-emissivity surface. (**f**) Longwave experiment comparing two geometrically identical, thermally insulated model canyons with identical high-emissivity asphalt grounds. The experimental canyon used retro-reflective low-emissivity walls, whereas the control canyon used highly reflective high-emissivity walls. The ground was maintained at prescribed temperatures in the absence of solar illumination, while the wall temperatures evolved freely. Pyrgeometers positioned above the canyon openings measured upward longwave irradiance. **(g)** Thermal-infrared images of the two model canyons at a prescribed ground temperature of 60 °C. The color scale represents relative infrared radiance in arbitrary units, displayed using the same linear scale for both canyons. The stronger infrared signal from the retro-reflective low-emissivity canyon indicates greater upward longwave radiation through the canyon opening, as quantified independently by the pyrgeometer measurements in (h). **(h)** Experimental and simulated upward longwave irradiances as functions of the prescribed ground temperature. Symbols and solid lines represent experimental results, whereas dashed lines represent simulations. The simulations reproduce the measured trend: the retro-reflective low-emissivity canyon produces progressively greater upward longwave irradiance than the high-emissivity control as the ground temperature increases, with an enhancement of approximately 90 W $m^{-2}$ at 60 °C. The inset shows the measured wall-temperature profiles along the canyon height at a ground temperature of 60 °C; these spatially resolved profiles were used directly as boundary-temperature inputs in the simulations. **(i)** Schematic of the shortwave experiment in which the two model canyons were illuminated by a solar simulator. The incidence angle, $\theta_i$, denotes the angle between the incident solar beam and the façade surface normal and was varied from 55° to 75° by tilting the platform beneath the model canyons. **(j)** Steady-state ground temperatures of the two model canyons as functions of the incidence angle, $\theta_i$, under a solar irradiance of 700 W $m^{-2}$. The retro-reflective low-emissivity canyon remains cooler over the entire measured angular range, with the largest ground-temperature reduction occurring near $\theta_i$ = 55° to 60°. In (h) and (j), error bars indicate the mean ± standard deviation of three independent measurements.

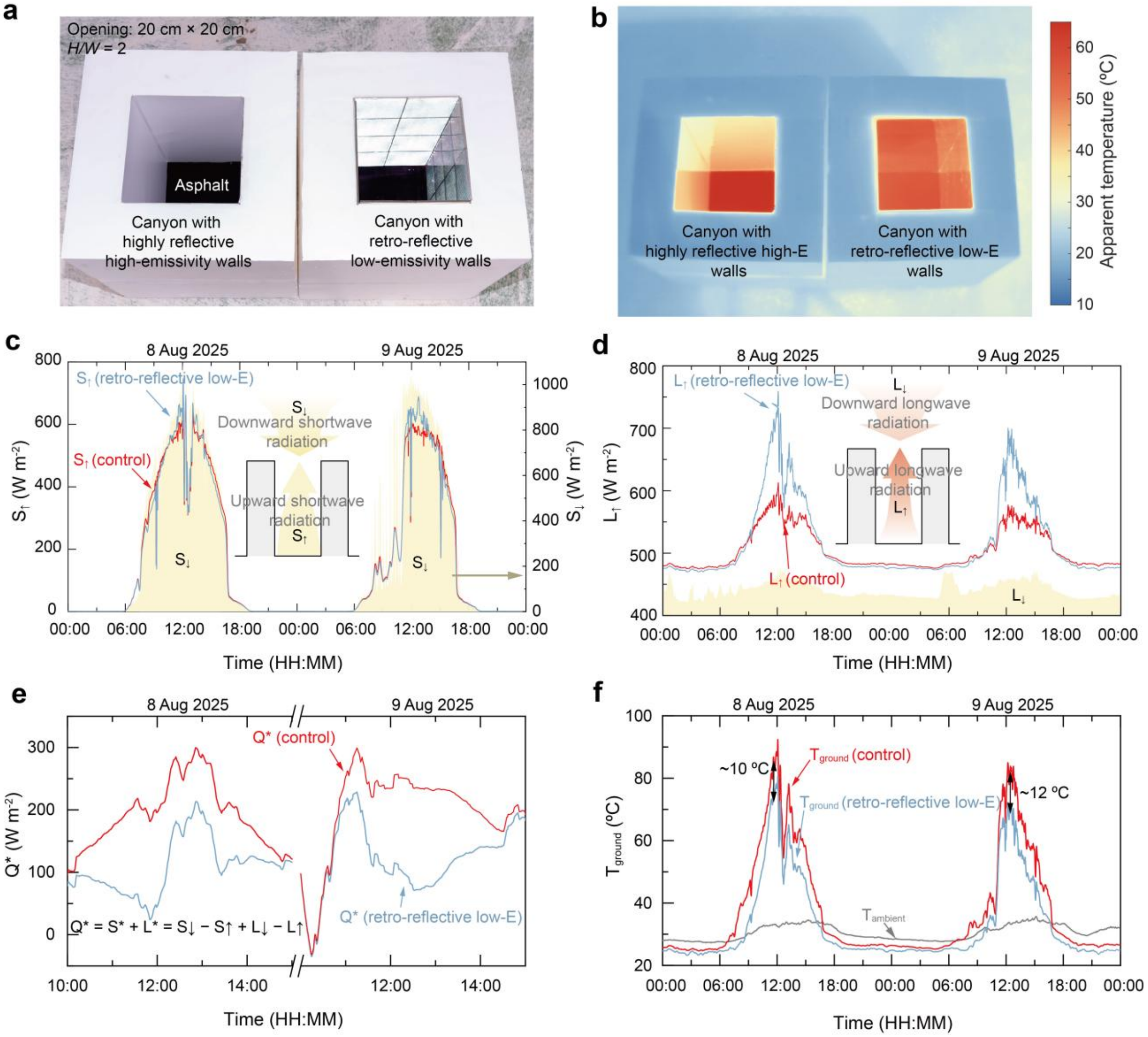

**Fig. 3. Outdoor validation of urban-canyon cooling by retro-reflective low-emissivity façades.** (**a**) Photograph of two thermally insulated scale-model canyons with identical asphalt ground surfaces and either retro-reflective low-emissivity walls or highly reflective high-emissivity (high-E) control walls. Each canyon has a 20 cm × 20 cm opening and a height-to-width aspect ratio, ($H/W$), of 2. (**b**) Thermal-infrared images of the two model canyons showing apparent surface temperatures. The asphalt ground appears cooler in the retro-reflective low-emissivity canyon than in the high-emissivity control. Because the low-emissivity walls act as infrared mirrors, they reflect

thermal radiation from the hot ground toward the camera and consequently appear warmer; this apparent temperature should not be interpreted as the physical wall temperature. (**c**) Upward and downward shortwave irradiances measured at the canyon openings using pyranometers. $S_{\uparrow}$ and $S_{\downarrow}$ denote the upward and downward shortwave irradiances, respectively. The retro-reflective low-emissivity canyon exhibits higher upward shortwave irradiance during daytime than the high-emissivity control, demonstrating enhanced rejection of incident solar radiation. (**d**) Upward and downward longwave irradiances measured at the canyon openings using pyrgeometers. $L_{\uparrow}$ and $L_{\downarrow}$ denote the upward and downward longwave irradiances, respectively. The retro-reflective low-emissivity canyon exhibits higher upward longwave irradiance, demonstrating that the low-emissivity walls redirect ground-emitted thermal radiation through the canyon opening. (**e**) Net all-wave radiative flux, $Q^*$, calculated as $Q^* = S^* + L^* = (S_{\downarrow} - S_{\uparrow}) + (L_{\downarrow} - L_{\uparrow})$. Positive $Q^*$ indicates net radiative energy uptake by the canyon. Integrated over the daytime intervals shown, the retro-reflective low-emissivity canyon exhibits 43% lower net radiative energy uptake than the highly reflective high-emissivity control. (**f**) Ground and ambient air temperatures measured continuously on 8 and 9 August 2025. The retro-reflective low-emissivity canyon achieves a maximum daytime ground-temperature reduction of approximately 12 °C. In (**c**) to (**f**), blue and red curves represent the retro-reflective low-emissivity and high-emissivity control canyons, respectively; the gray curve in (**f**) represents ambient air temperature, and the yellow shading in (**c**) and (**d**) represents downward irradiance. Times are Hong Kong local time.

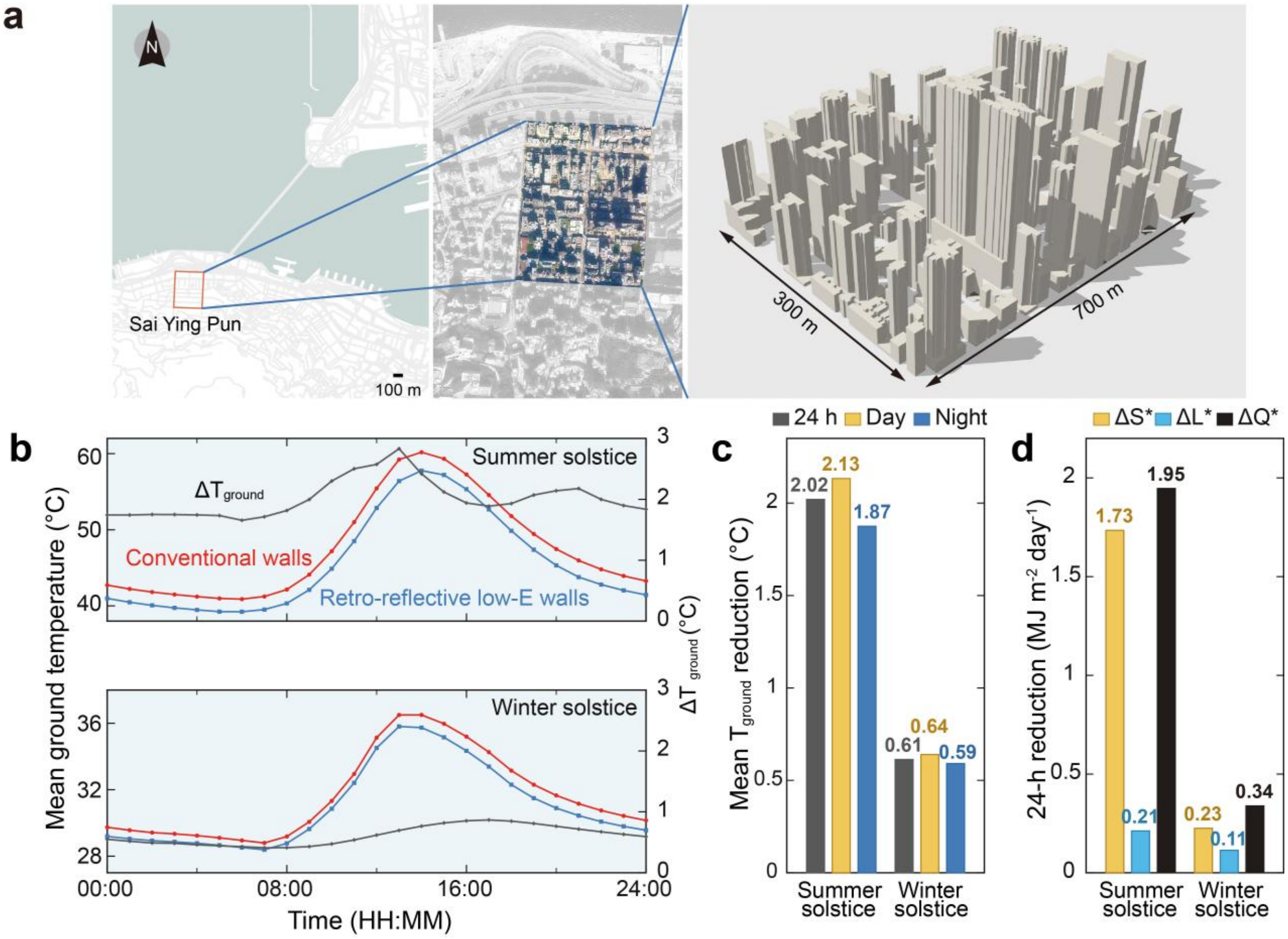

**Fig. 4. District-scale thermal and radiative performance of retro-reflective low-emissivity façades in Hong Kong.** (**a**) Location, aerial view, and three-dimensional morphological model of the simulated 300 m × 700 m urban district in Sai Ying Pun, Hong Kong. (**b**) Simulated diurnal variations in district-mean ground temperature under summer- and winter-solstice conditions for the conventional-wall case (red) and the retro-reflective low-emissivity case (blue). The gray curves show the difference of the two, the ground-temperature reduction, $\Delta T_{ground}$. Positive $\Delta T_{ground}$ indicates a lower ground temperature when retro-reflective low-emissivity façades are used. Times are Hong Kong local time. (**c**) Ground-temperature reductions averaged over the full 24-hour cycle (black), daytime (yellow), and nighttime (blue). Daytime is defined as the interval from sunrise to sunset, and nighttime comprises the remaining portions of the 24-hour cycle. All

averages are time-weighted. The 24-hour mean ground-temperature reduction decreases from 2.02 °C in summer to 0.61 °C in winter, demonstrating strong summer cooling with a modest wintertime penalty. (**d**) Twenty-four-hour reductions in district-scale shortwave (yellow), longwave (blue), and total (black) net radiative heat loads. The radiative fluxes were summed over all ground, façade, and roof surfaces, normalized by the horizontal area of the modeled district, and integrated over 24 hours. Following the net-inward flux convention in Eq. 1, the plotted quantities are defined as: $\Delta S^* = S^*_{control} - S^*_{retroreflective\ low-E}$, $\Delta L^* = L^*_{control} - L^*_{retroreflective\ low-E}$, and $\Delta Q^* = Q^*_{control} - Q^*_{retroreflective\ low-E} = \Delta S^* + \Delta L^*$. Positive values indicate a lower net inward radiative heat load in the retro-reflective low-emissivity case.

# Methods

## Effective canyon emissivity simulations

The effective canyon emissivity ($\varepsilon_{\text{eff}}$) presented in Fig. 1c and Extended Data Figs. 1–3 was calculated using the Surface-to-Surface Radiation interface in the Heat Transfer Module of COMSOL Multiphysics. A two-dimensional rectangular canyon cross-section with an aspect ratio of $H/W = 2$ was used for Fig. 1c and Extended Data Figs. 1 and 2. The ground was treated as a blackbody with an emissivity of $\varepsilon_{\text{g}} = 1$, whereas the two façades were treated as opaque gray surfaces at a fixed temperature of $T_{\text{w}} = 30$ °C. Except for the specularity analysis in Extended Data Fig. 2, all longwave radiation not emitted by the façades was reflected specularly. The Ray Shooting method was used to account for shadowing and multiple specular reflections. External thermal irradiation was suppressed by setting the ambient radiation temperature to 0 K. The canyon opening was represented by a blackbody at 0 K, and the longwave radiation escaping through this boundary was integrated to obtain $L_{\text{canyon}}(T_{\text{g}}, T_{\text{w}})$. The effective canyon emissivity was defined as

$$\varepsilon_{\text{eff}} = \frac{L_{\text{canyon}}(T_{\text{g}}, T_{\text{w}})}{A_g \sigma T_g^4} \tag{3}$$

where $A_g$ is the ground area and $\sigma$ is the Stefan–Boltzmann constant. In Extended Data Fig. 2, the specular fraction of the total wall reflectance was varied while the wall emissivity and total wall reflectance were held constant.

## Canyon solar absorption simulations

The canyon solar absorption shown in Fig. 1e was simulated using the Surface-to-Surface Radiation interface in COMSOL Multiphysics. Only the solar spectral band was included. A three-dimensional canyon model with $H/W = 2$ was constructed. The ground was treated as a blackbody, and canyon absorption was defined as the shortwave power absorbed by the ground. For ideal diffusely reflective walls, each façade was specified as an ideal Diffuse Mirror (unit diffuse reflectivity and zero absorptivity). For the ideal retroreflector case, each façade was specified as a blackbody, which means radiation reaching a façade was removed from the computational domain and the removed power was excluded from canyon absorption. This absorbing numerical boundary was used only as a surrogate for perfect retroreflection back out of the canyon, and it does not represent the physical solar absorptivity of the retro-reflective façade. Longwave emission was suppressed by setting temperatures to zero for this shortwave-only calculation. A collimated External Radiation Source represented direct sunlight, with its direction updated from the solar zenith and azimuth angles. The canyon-absorbed irradiance was integrated over the ground area and over each day, and the calculation was repeated for each day of the year.

## Retroreflection simulations

The angular retroreflectance in Extended Data Fig. 4 was calculated using the Geometrical Optics interface in the Ray Optics Module of COMSOL Multiphysics. The modeled corner-cube array had a projected element width of 1.2 mm and a center-to-center pitch of 2 mm. The corner-cube tilt angle, $\beta$, was defined relative to the flat front surface of the tile, whereas the incidence angle, $\theta_i$, was defined between the incident ray and the normal to this surface. Primary rays at a wavelength of 553 nm were released uniformly from a planar boundary spanning one array period. Air and poly(methyl methacrylate) (PMMA) were assigned as the incident and corner-cube media, respectively, with the PMMA refractive index taken from references[51,52]. Refraction, Fresnel reflection, and total internal reflection at the air–PMMA interfaces were included. The power and propagation direction of each exiting ray were recorded. A ray was classified as retroreflected when the angular deviation between its exit and incident direction was no greater than 0.1°. Retroreflectance was calculated as the total power of these rays divided by the incident power.

## Radiative-transfer simulations of the scale-model canyons

The upward longwave irradiances shown by the dashed lines in Fig. 2h were calculated using the Surface-to-Surface Radiation interface in a three-dimensional model reproducing the geometry of the experimental canyons. Measured ground and wall temperatures were assigned to the simulation. The calculation therefore evaluated radiative exchange using the experimentally measured temperature distributions and did not solve heat conduction or convective heat transfer. The ground and the highly reflective high-emissivity control walls were treated as diffuse gray surfaces with a longwave emissivity of 0.9. The retro-reflective low-emissivity walls were treated as opaque surfaces with a longwave emissivity of 0.1 and a specular longwave reflectance of 0.9. The upward longwave irradiance was obtained by integrating the upward radiative flux across the canyon opening and dividing it by the opening area.

## Urban microclimate simulations

The district-scale calculations presented in Fig. 4 were performed using a transient heat-transfer model in COMSOL Multiphysics. The model coupled heat conduction within the buildings and ground with surface-to-surface radiative exchange and convective heat transfer at the exposed surfaces. A three-dimensional geometry covering a 300 m × 700 m district in Sai Ying Pun, Hong Kong, was obtained using 3D City Loader and reconstructed in COMSOL Multiphysics. All building volumes were modeled as homogeneous concrete, with a thermal conductivity of 1.8 $W\ m^{-1}\ K^{-1}$, a density of 2300 $kg\ m^{-3}$, and a specific heat capacity of 880 $J\ kg^{-1}\ K^{-1}$ [53]. The subsurface ground domain was approximated as homogeneous wet soil, with a thermal conductivity of 2.6 $W\ m^{-1}\ K^{-1}$, a density of 2100 $kg\ m^{-3}$, and a specific heat capacity of 1600 $J\ kg^{-1}\ K^{-1}$ [54]. These properties correspond to volumetric heat capacities of 2.02 and 3.36 $MJ\ m^{-3}\ K^{-1}$ for the buildings and ground, respectively.

Two façade configurations were compared while all other material and environmental inputs were held constant. The conventional control façades were assigned a solar albedo of 0.4 and a longwave emissivity of 0.93, consistent with representative optical properties used for conventional urban façades in urban-climate simulations[55]. For the retro-reflective low-emissivity façades, the theoretically calculated incidence-angle-dependent retroreflectance of the $\beta = 10°$ structure shown in Extended Data Fig. 4 was prescribed as the shortwave optical input. Their longwave emissivity was 0.1, and the reflectance of 0.9 was treated as specular. The roofs had a solar diffusive reflectivity of 0.4 and a longwave emissivity of 0.93, identical to the conventional control walls. The exposed ground had a solar diffusive reflectivity of 0.2 and a longwave emissivity of 0.9, with diffuse reflection in both spectral bands.

The solar positions were calculated for Hong Kong under summer- and winter-solstice conditions. Hourly 2-m air-temperature data for Sai Ying Pun under the corresponding summer- and winter-solstice conditions were obtained from Open-Meteo Historical Weather API and linearly interpolated in time for use as the ambient-temperature condition. The effective sky temperature was set to 20 °C, with a longwave emissivity of 0.85 and an atmospheric transmissivity of 0.15. The lower boundary of the ground domain, located 5 m below the surface, was maintained at 25 °C, using the long-term subsurface temperature in Hong Kong as a regional reference. A spatially uniform and time-independent boundary heat source of 130 W $m^{-2}$ was applied to the exposed ground as a prescribed model input. The same value was used in both façade cases so that the comparison isolated the effects of the façade radiative properties.

Convective heat transfer was imposed through surface heat-flux boundary conditions; the airflow field within the district was not explicitly solved. The local wind speed u at height z was prescribed using the power-law profile u = 2(z/30)^0.35 m $s^{-1}$, corresponding to a reference wind speed of 2 m $s^{-1}$ at a height of 30 m and an exponent of 0.35 for dense urban terrain[14]. The local convective heat-transfer coefficient was calculated as h = 8.3 + 2.5u W $m^{-2}$ $K^{-1}$ [56]. The same wind profile was applied to both façade configurations. For each seasonal case, the corresponding 24-h forcing cycle was repeated for eight consecutive days to reduce the influence of the initial thermal conditions, and the results from the eighth day were used for analysis.

The district-mean ground and wall temperatures were calculated as area-weighted averages over all exposed ground and façade surfaces, respectively:

$$\bar{T} = \frac{\int_A T dA}{A} \tag{4}$$

The ground-temperature reduction was defined as

$$\Delta T_{ground} = \bar{T}_{ground,control} - \bar{T}_{ground,retro-low-E} \tag{5}$$

Daytime and nighttime averages were calculated over the sunrise-to-sunset and sunset-to-sunrise intervals, respectively, using time-weighted averaging.

District-scale radiative fluxes were calculated by integrating the net radiative power over all exposed ground, façade, and roof surfaces and dividing the sum by the horizontal plan area of the modeled district (300 m × 700 m).

Net shortwave, longwave, and total radiative fluxes were defined as $S^* = S_\downarrow - S_\uparrow$, $L^* = L_\downarrow - L_\uparrow$, and $Q^* = S^* + L^*$, respectively. The differences shown in Fig. 4d were calculated as

$$\Delta X^* = X^*_{control} - X^*_{retro-low-E}, X = S, L, or\ Q \tag{6}$$

A positive value therefore indicates a reduction in net radiative energy uptake, equivalent to an increase in net outgoing radiative flux, in the retro-reflective low-emissivity case. For Fig. 4d, these flux differences were integrated over the 24-h cycle and are reported in MJ $m^{-2}$ $day^{-1}$.

## Device fabrication

Each retro-reflective low-emissivity tile measured 10 cm × 10 cm and comprised three functional layers. A diffuse solar-reflective polyethylene terephthalate (PET) film (LGT150RA, Huizhou Langu Electronic Technology Co., Huizhou, China), with a measured solar reflectance of 0.94, was placed behind an injection-molded PMMA corner-cube array. A commercial indium-tin-oxide-coated PET film (SMH19H-5, Shenzhen Siyu Industrial Products, Shenzhen, China) was laminated onto the flat front surface, with the ITO-coated side facing outward. The stand-alone ITO-coated PET film had an AM1.5G solar-weighted transmittance of 57.9%, a visible transmittance of 78.0% over 400–780 nm, and a near-infrared transmittance of 33.8% over 780–2500 nm.

The master corner-cube pattern was produced by precision machining. A nickel mold insert replicating the microstructure was subsequently fabricated by electroforming, and the PMMA corner-cube arrays were produced by injection molding using this insert.

## Optical characterization

Total infrared reflectance was measured using a Fourier-transform infrared spectrometer (Nicolet 6700, Thermo Scientific) equipped with an integrating-sphere accessory (Mid-IR IntegratIR, PIKE Technologies). Angle-resolved specular infrared reflectance was measured using the same spectrometer equipped with a VeeMAX III variable-angle specular-reflectance accessory (PIKE Technologies), with the incidence angle varied from 30° to 80° in 5° increments. The 300 K blackbody-weighted specular reflectance was calculated over 4–20 μm as

$$\bar{R}_{IR} = \frac{\int_{4\ \mu m}^{20\ \mu m} R(\lambda) I_{BB}(\lambda, 300\ K) d\lambda}{\int_{4\ \mu m}^{20\ \mu m} I_{BB}(\lambda, 300\ K) d\lambda} \tag{7}$$

Shortwave spectral transmittance and reflectance were measured over 300 nm to 2500 nm using a UV–Vis–NIR spectrophotometer (Cary 5000, Agilent) equipped with an integrating sphere. Solar-weighted values were calculated using the ASTM G173 AM1.5G solar spectrum.

Retroreflectance was measured at 633 nm with the tile mounted on a rotational stage. A beamsplitter allowed the returned beam to be collected close to the incident optical path, and the returned power was normalized using the monitored incident signal and a silver reference with a calibrated reflectance of 0.95.

Angle-dependent total reflectance was measured at 633 nm using a 6-inch integrating sphere (RTC-060-SF-CLIP, Labsphere) with a center-mounted sample holder. The angular response of a corner-cube retroreflector is governed primarily by its geometry. Because the refractive index of PMMA varies only weakly over the visible and near-infrared range in which it remains transparent, a qualitatively similar angular dependence is expected at other solar wavelengths, although the absolute reflectance remains wavelength dependent.

Thermal-infrared images were acquired using an infrared camera (Ti480 PRO, Fluke) over its 7.5–14 μm detection band. For images reported as apparent temperature, the camera emissivity setting was fixed at 0.95 to provide a consistent radiance-to-temperature conversion. Temperatures displayed for the low-emissivity surfaces therefore represent apparent temperatures and should not be interpreted as their physical surface temperatures.

## Indoor demonstrations

The indoor experiments compared two geometrically identical model canyons. The experimental canyon had retro-reflective low-emissivity walls, whereas the control canyon had highly reflective high-emissivity walls with a solar reflectance of 0.94 and a longwave emissivity greater than 0.9. Each canyon had a 20 cm × 20 cm opening, a height of 40 cm, and an aspect ratio of $H/W = 2$. Both models contained identical high-emissivity asphalt ground surfaces and were constructed using identical structural substrates. The exterior surfaces of the walls and ground were insulated with 10-cm-thick expanded-polystyrene foam to minimize conductive heat exchange with the surroundings.

For the shortwave experiment, the two model canyons were exposed to a constant solar irradiance of 700 W $m^{-2}$ using a solar simulator (ORIEL Sol3A, Newport, USA). The incidence angle, $\theta_i$, defined between the incident beam and the façade surface normal, was varied from 55° to 75° by tilting the platform beneath the canyon models. Ground temperatures were measured using thermocouples attached to the centers of the asphalt bases and recorded using a data logger (NI-9213, National Instruments, USA). Measurements at each angle were continued until the recorded ground temperatures showed no appreciable temporal variation. Each condition was measured independently three times. Upward shortwave irradiance at each canyon opening was measured using a pyranometer (SP-110, Apogee Instruments, USA).

For the longwave experiment, the asphalt ground was heated to a series of controlled temperatures using a PID controller (E5CC-QX2ASM-802, OMRON, Japan). Ground temperature and wall temperatures were recorded using thermocouples. The measured wall-temperature profiles were subsequently used as inputs to the radiative-transfer simulations described above. Upward longwave irradiance at each canyon opening was measured using a pyrgeometer (SL-610, Apogee Instruments, USA) with a spectral response of 5–30 μm. Each ground-temperature condition was measured independently three times.

## Outdoor demonstrations

The outdoor experiment used the same two canyon configurations: a canyon with retro-reflective low-emissivity walls and a control canyon with highly reflective high-emissivity walls. A downward-facing pyranometer (SP-110, Apogee Instruments, USA) and pyrgeometer (SL-610, Apogee Instruments, USA) were positioned above each canyon opening to measure the upward shortwave and longwave irradiances, respectively. A separate upward-facing pyranometer (SP-510, Apogee Instruments, USA) and pyrgeometer (SL-510, Apogee Instruments, USA) measured the downward shortwave and longwave irradiances from the sky.

Ground temperatures were measured using thermocouples attached to the centers of the asphalt ground surfaces. Thermocouple signals were recorded using an NI-9213 temperature-input module, and radiometer signals were recorded using an NI-6218 analog-input module (National Instruments, USA). All measurements were acquired at 1 Hz and averaged over 5 minutes for plotting. The experiment was conducted on the rooftop of the Chow Yei Ching Building at the University of Hong Kong on 8 and 9 August 2025. All reported times are Hong Kong Time.

Net shortwave, longwave, and all-wave radiative fluxes were calculated as $S^* = S_{\downarrow} - S_{\uparrow}$, $L^* = L_{\downarrow} - L_{\uparrow}$, and $Q^* = S^* + L^*$, respectively. Daytime radiative energy uptake was obtained by integrating positive $Q^*$ from 10:00 to 15:00 on each day. The percentage reduction was calculated as $100(E_{control} - E_{retro-low-E})/E_{control}$.

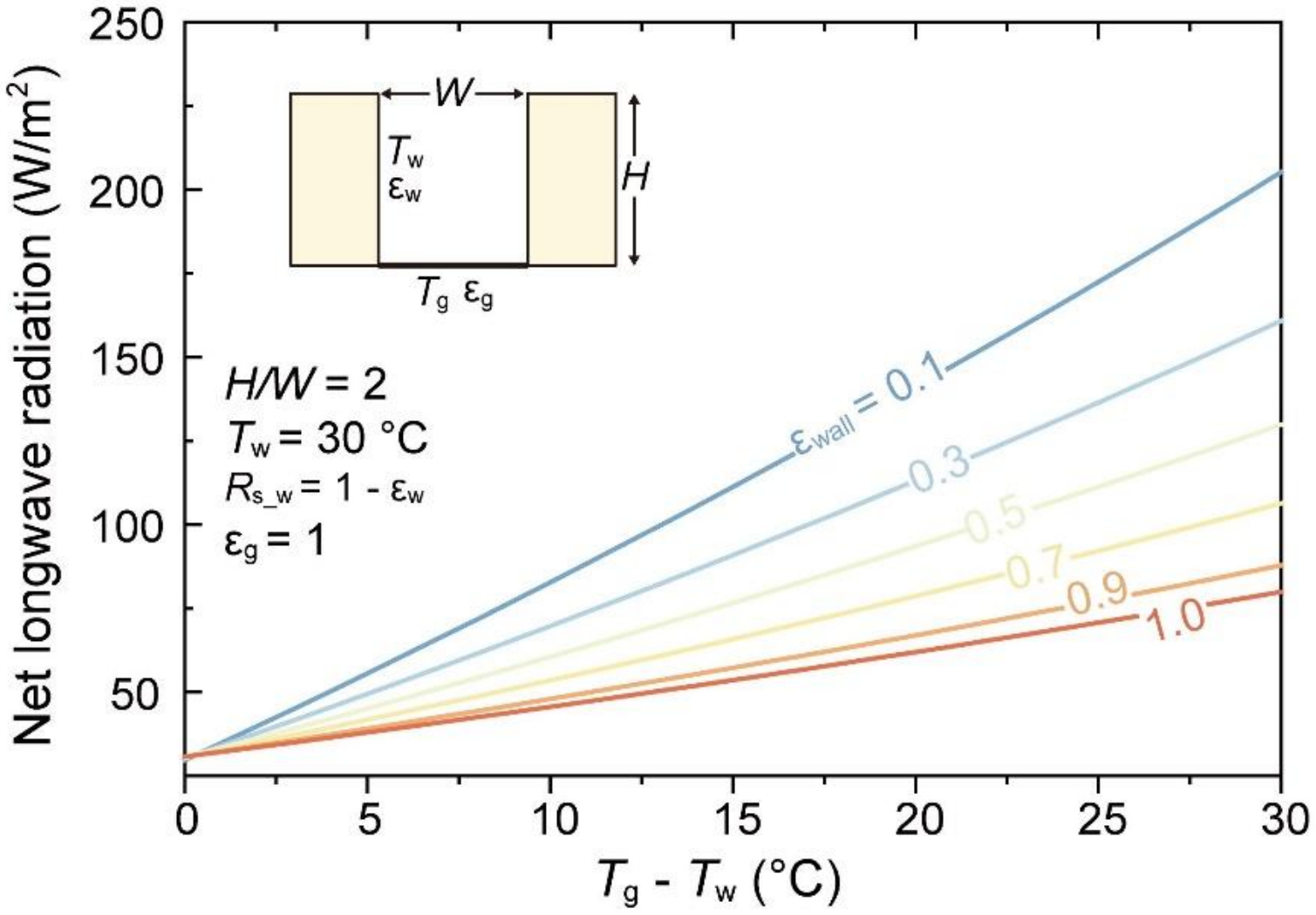

**Extended Data Fig. 1.**

Simulated longwave radiation escaping through the canyon opening as a function of the ground–wall temperature difference, $T_{\mathrm{g}} - T_{\mathrm{w}}$, for different wall emissivities, $\varepsilon_{\mathrm{w}}$. The simulations assume $H/W = 2$, $T_{\mathrm{w}} = 30\ °C$, and $\varepsilon_{\mathrm{g}} = 1$. The walls are opaque, and all longwave radiation not emitted by the walls is reflected specularly.

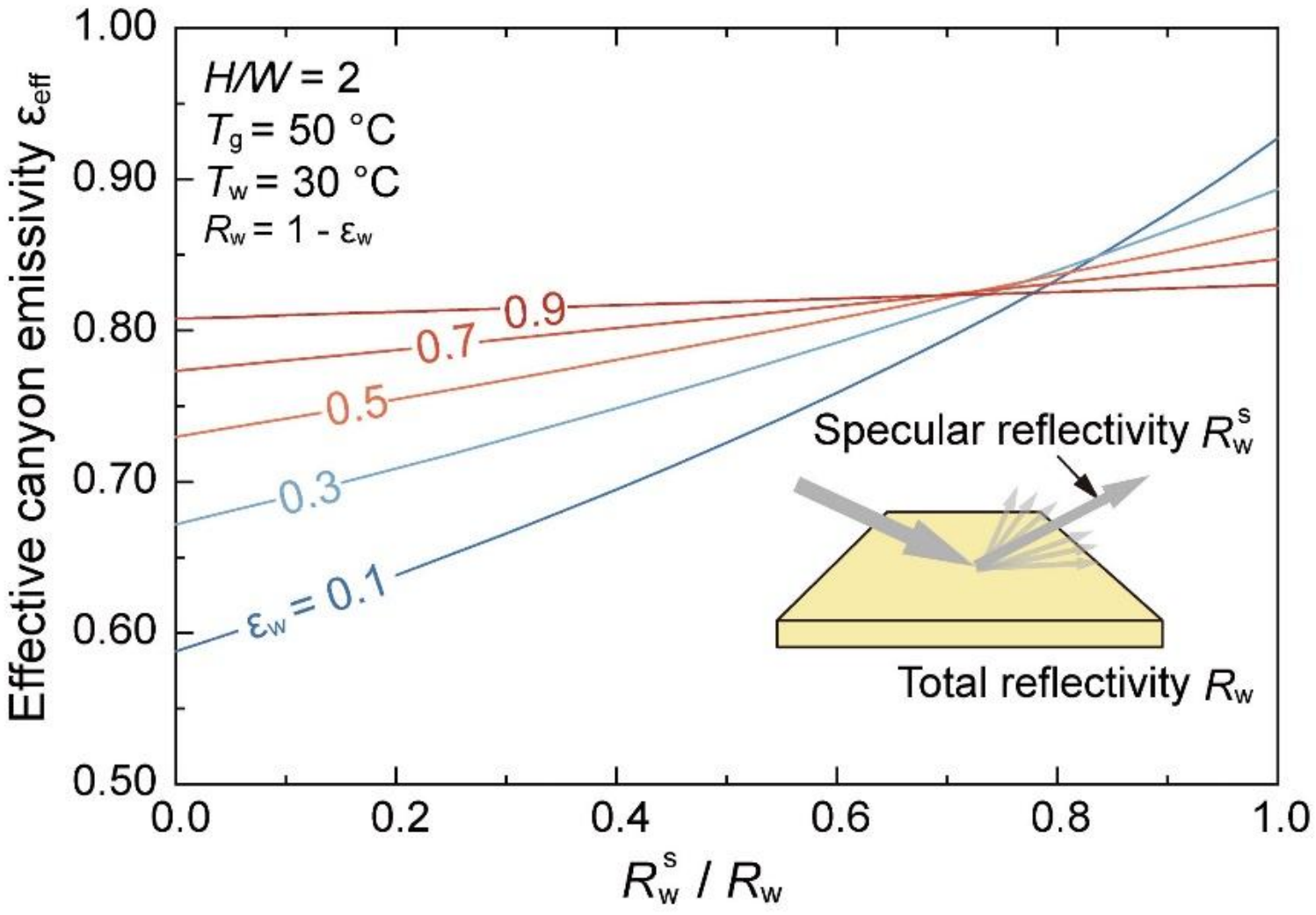

**Extended Data Fig. 2.**

Simulated effective canyon emissivity, $\varepsilon_{\mathrm{eff}}$, as a function of the specular fraction of the total wall longwave reflectance, $R_w^s/R_w$, for different wall emissivities, $\varepsilon_{\mathrm{w}}$. Here, $R_w^s$ is the specular component of the wall reflectance and $R_w = 1 - \varepsilon_{\mathrm{w}}$ is the total reflectance of the opaque wall. The simulations assume $H/W = 2$, $T_{\mathrm{g}} = 50\ °C$, $T_{\mathrm{w}} = 30\ °C$, and $\varepsilon_{\mathrm{g}} = 1$.

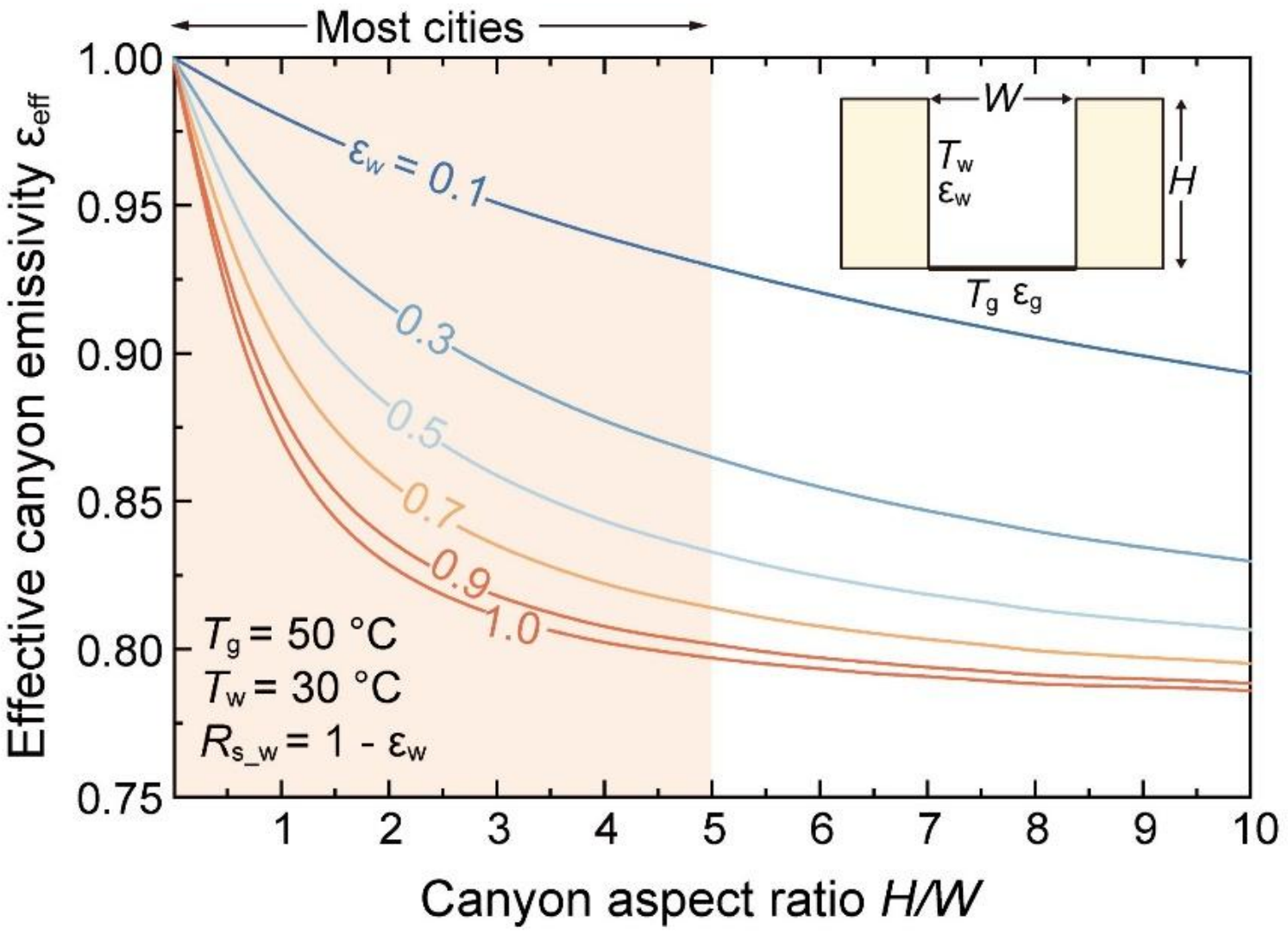

**Extended Data Fig. 3.**

Simulated effective canyon emissivity, $\varepsilon_{\mathrm{eff}}$, as a function of canyon aspect ratio, $H/W$, for different wall emissivities, $\varepsilon_{\mathrm{w}}$. The simulations assume $T_{\mathrm{g}} = 50\ °C$, $T_{\mathrm{w}} = 30\ °C$, and $\varepsilon_{\mathrm{g}} = 1$. The walls are opaque, and all non-emitted longwave radiation is reflected specularly.

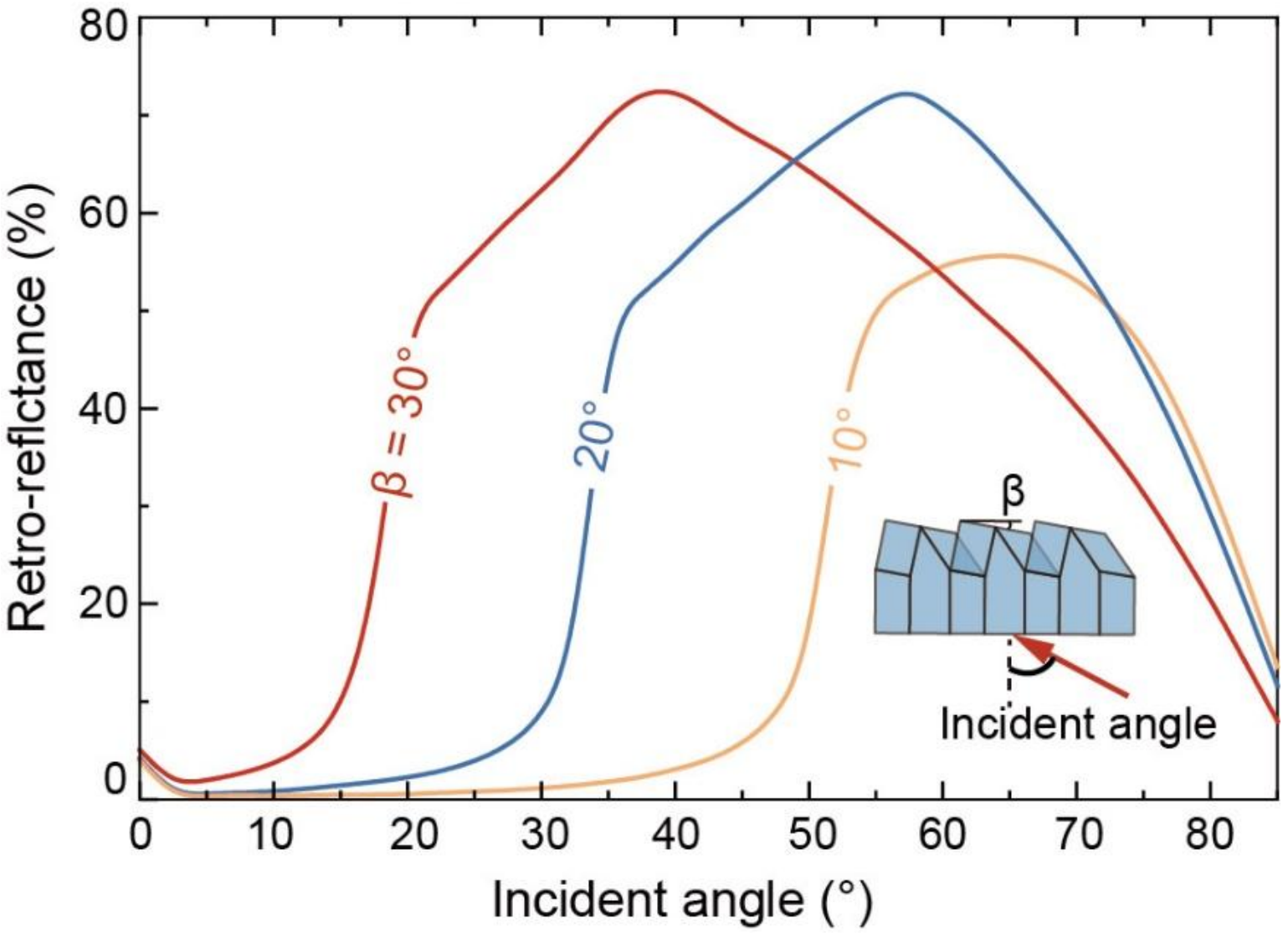

**Extended Data Fig. 4.**

Simulated retroreflectance of the ideal PMMA corner-cube array as a function of incidence angle, $\theta_i$, for corner-cube tilt angles of $\beta = 10°, 20°, and\ 30°$. The incidence angle is measured relative to the normal to the flat front surface, whereas $\beta$ is measured relative to the flat front surface itself. Increasing $\beta$ shifts the maximum retroreflectance toward smaller incidence angles.

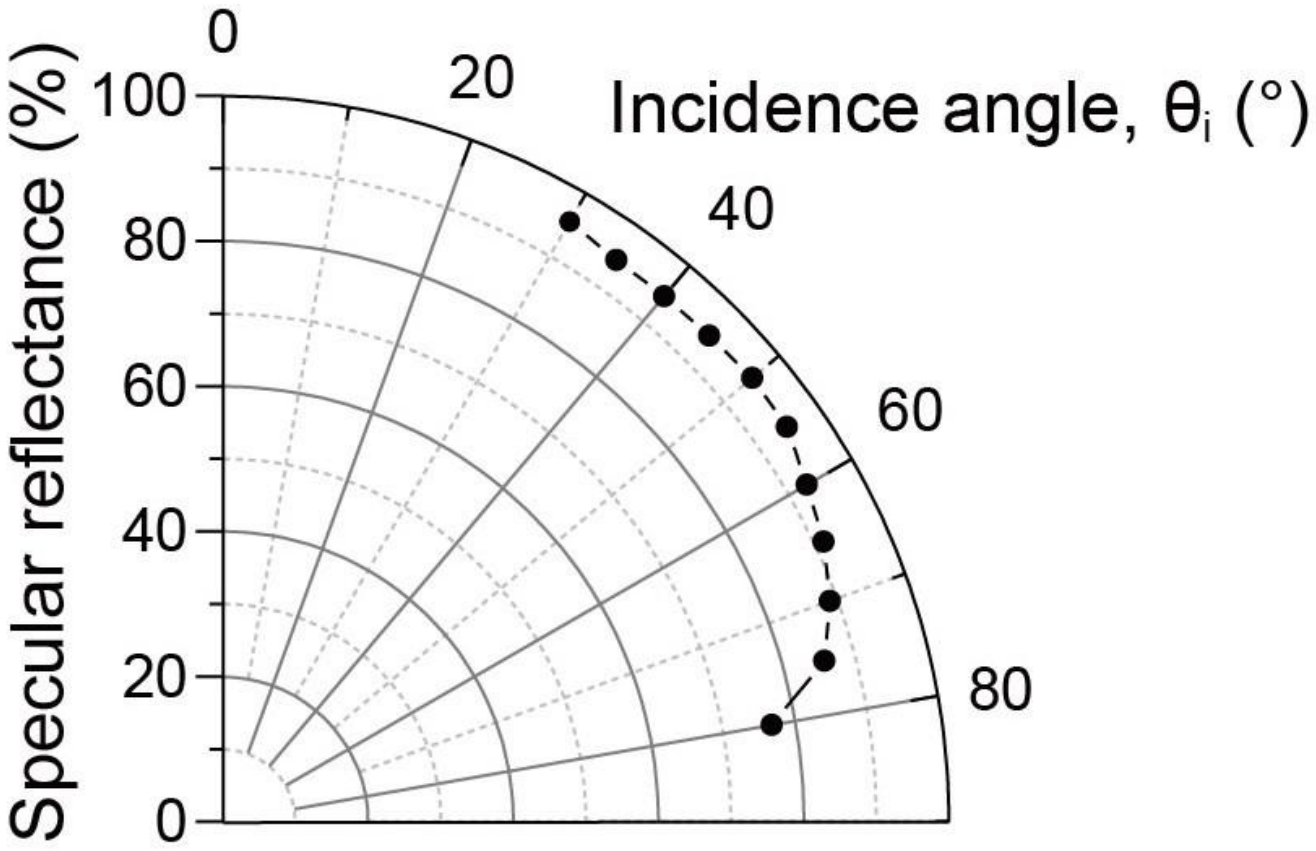

**Extended Data Fig. 5.**
Angle-dependent specular infrared reflectance of the complete retro-reflective low-emissivity tile. Each value was calculated by weighting the measured reflectance spectrum with the spectral radiance of a 300 K blackbody and integrating over 4–20 μm. The incidence angle, $\theta_i$, was varied from 30° to 80° in 5° increments. The dashed line is a guide to the eye.

**Author contributions:** Y.Z., F.Y. and X.Y. conceived the concept. Y.Z. and F.Y. performed most of the experiments, numerical simulations and wrote the manuscript. H.W., S.W., and B.C. gave advice on urban microclimate simulations. M.D. gave advice on the concept. Y.W. and S.X. contributed to data analysis. P.L. and C.W. performed the retroreflection characterizations. C.S. and C.W. contributed to the outdoor demonstrations. S.L., H.C., and P.C.Y.C. contributed to the optical characterizations. L.Y. gave advice on writing. J.Z. advised the project process. X.Y. supervised the whole project and amended manuscript.

**Competing interests:** The authors declare no competing interests.